\documentclass[
  reprint,
  aps,
  prl,
  amsmath,
  amssymb
]{revtex4-2}

\usepackage{graphicx}
\usepackage{dcolumn}
\usepackage{bm}
\usepackage{xcolor}

\begin{document}

\title{Gyroradius-selective turbulent screening of impurities}

\author{J. Dominski}
 \email{jdominsk@pppl.gov}
\author{F. I. Parra}%
\author{T. Adkins}%
\author{T. Barbui}%
\author{L. F. Delgado}%
\affiliation{%
Princeton Plasma Physics Laboratory, 100 Stellarator Road, Princeton, New Jersey 08540, USA
}

\author{P. Maget}
\author{P. Manas}
\affiliation{CEA, IRFM, 13108 Saint-Paul-lez-Durance, France}

\date{\today}
\begin{abstract}
Gyroaveraged turbulent E$\times$B advection is found to reduce the accumulation of impurities. It lowers the impurity peaking factor, producing a minimum for impurities with a particular value of the thermal Larmor radius. The reduction in the peaking factor strengthens when the ion temperature gradient increases and can yield flat or hollow impurity density profiles. Both nonlinear gyrokinetic and tracer particle simulations link this behavior to finite-Larmor-radius modifications to the turbulent E$\times$B drift of the impurities. At small Larmor radii, particles sample short-scale turbulence, with clusters of trajectory loops associated with rapid velocity decorrelation. At larger radii, gyroaveraging weakens these structures, bringing the velocity correlations closer to the quasilinear prediction. Thermal averaging of this response favors outward transport driven by the temperature gradient, reducing impurity peaking. This thermodiffusive screening is most effective for a particular value of the impurity thermal gyroradius, providing an explanation for the peaking-factor minimum. 
\end{abstract}

\maketitle

\paragraph{Introduction. }

Core impurity accumulation remains a major obstacle to burning-plasma operation~\cite{Angioni2025,DelgadoAparicio2026}. Fuel dilution and impurity radiation can hinder access to efficient burning conditions and even trigger radiative collapse~\cite{Puetterich2010,Ostuni2022, Bierwage2022,Boozer2021}.  Yet impurities are unavoidable: fusion produces helium ash, seeded impurities facilitate divertor detachment, and tungsten enters the plasma through sputtering of plasma-facing components. Experiments also show that impurity accumulation is not inevitable.  Flat or hollow core profiles of helium and boron have been observed in ASDEX Upgrade at high neutral-beam power~\cite{Kappatou2019}, and similarly weak tungsten peaking has been reported in strongly heated WEST plasmas~\cite{Goniche2020}. Quasilinear transport calculations, which neglected the nonlinear turbulent E$\times$B advection, did not reproduce the light impurity observations~\cite{Kappatou2019,McDermott2022}. In a complementary study of ASDEX Upgrade, Manas et al.~\cite{Manas2020} found that quasilinear and nonlinear gyrokinetic simulations predicted different responses of boron peaking to fast ions at high neutral-beam power. Motivated by these discrepancies, we investigate how nonlinear turbulent E$\times$B advection affects impurity peaking in a WEST plasma as the ion temperature gradient (ITG) increases.
 
Turbulent impurity transport arises from the fluctuating E$\times$B drift, $\mathbf v_E$. The resulting radial particle flux is given by
\begin{equation}
\Gamma_Z^{\rm turb}
=
\left\langle
\int\!\mathrm d^3v\,
g_Z\,\overline v_E^{\,r}
\right\rangle_{\mathrm{FS},t}.
\label{eq:kinetic_flux}
\end{equation}
In this expression, $g_Z$ is the perturbed trace distribution function, $\overline v_E^{\,r}$ is the radial E$\times$B drift gyroaveraged over the impurity Larmor orbit, and $\langle\cdot\rangle_{\mathrm{FS},t}$ denotes a flux-surface and time average. 

The gyroaveraged E\(\times\)B drift \(\overline{\mathbf v}_E\) enters the particle flux directly through its radial component \(\overline v_E^{\,r}\) and indirectly through \(g_Z\). This indirect dependence is nonlinear because the source term driving \(g_Z\), linear in \(\overline{\mathbf v}_E\) at a fixed position, is evaluated along trajectories that are themselves perturbed by this drift, see Eq.~\eqref{eq:reduced_tracer_solution}. This is the origin of the nonlinear response of \(g_Z\) to the field. This nonlinearity appears through the \emph{gyroaveraged turbulent advection} term \(\overline{\mathbf v}_E\cdot\nabla g_Z\) of the gyrokinetic equation, see  Eq.~\eqref{eq:reduced_tracer_evolution} with \(\dot{\mathbf R}=\overline{\mathbf v}_E\). Quasilinear impurity models omit this term~\cite{AngioniPeeters2006,Bourdelle2007,FulopNordman2009,TemaBiwole2026}.
 
Gyroaveraging makes the turbulent E\(\times\)B drift \(\overline{\mathbf v}_E\) depend on the impurity gyroradius---a finite-Larmor-radius (FLR) effect---and therefore on its mass \(m_Z\) and charge number \(Z\). The impurity thermal gyroradius is
\begin{equation}
\rho_Z=\frac{\sqrt{2m_ZT_i}}{ZeB},
\end{equation}
where \(B\) is the magnetic-field strength, $e$ the proton charge, and \(T_i\) is the common temperature of the main ions and impurities, assuming collisional thermal equilibration. 
FLR effects on impurity transport have been studied within quasilinear theory~\cite{HelanderZocco2018}, which neglects turbulent impurity advection. Barnes et al.~\cite{Barnes2012} retained nonlinear turbulent advection, but did not explore finite-gyroradius effects in their heavy-ion scaling analysis.

In this Letter, we identify a nonlinear FLR mechanism that reduces impurity penetration by reversing thermodiffusion -- the component of the particle flux driven by the ion temperature gradient. We explain the impurity flux reduction through the decay of particle velocity correlations caused by turbulent kicks along nonlinear particle trajectories. Gyroaveraging reduces this memory loss by weakening the influence of small-scale kicks. This mechanism is distinct from the polarization-drift and parallel-acceleration contributions discussed by Palade~\cite{Palade2023}.

\begin{table}[t]
\caption{Normalized logarithmic gradients.}
\label{tab:gradients}
\centering
\begin{ruledtabular}
\begin{tabular}{c c c c}
 Cases: & $a/L_{n_e}$ & $a/L_{T_e}$ & $a/L_{T_i}$ \\
\hline
Baseline & 1.17 & 3.99 & 2.56 \\
Strong turbulence & 1.17 & 3.99 & 4.80
\end{tabular}
\end{ruledtabular}
\end{table}
We take as reference a typical plasma discharge at low beta from the tokamak WEST, discharge \#61610 at $r/a\simeq0.5$, where $r$ is the minor-radius flux surface label and $a$ its value at the last closed flux surface. The impurity dynamics are governed by electrostatic turbulence: turbulent transport calculated with GX~\cite{Mandell2024} dominates the neoclassical contribution calculated with FACIT~\cite{Maget2020,Maget_PPCF2022,Fajardo_PPCF2022}, while electromagnetic effects are negligible given the small thermal to magnetic pressure ratio $\beta\simeq0.16\%$. The normalized logarithmic radial gradients of electron density $a/L_{n_e}=-a\partial_r\ln n_e$ and of the ion and electron temperatures $a/L_{T_s}=-a\partial_r\ln T_s$ are provided in Tab.~\ref{tab:gradients}, where $s = e$ for electrons and $s = i$ ions. Other plasma parameters and the description of our computational tools are given in Apps.~\ref{sec:testcase} and \ref{sec:computational_tools}.

\paragraph{Turbulent screening. }

Impurity accumulation is characterized by the peaking factor (PF), the normalized density gradient at zero radial particle flux. Positive, zero, and negative PF correspond respectively to peaked, flat, and hollow density profiles. The PF follows from decomposing the radial flux into diffusion, thermodiffusion, and residual pinch:
\begin{equation}
  \frac{\Gamma_Z}{n_Z}
  =
  \frac{D}{L_{n_Z}}
  +\frac{D_T}{L_{T_i}}
  +V_p,
  \label{eq:flux_decomposition}
\end{equation}
where $D$ is the particle diffusivity, $D_T$ is the thermodiffusion coefficient, and $V_p$ is the residual pinch velocity. The zero-flux peaking factor is therefore
\begin{equation}
  {\rm PF}
  \equiv
  \left.\frac{R}{L_{n_Z}}\right|_{\Gamma_Z=0}
  =
  -\frac{D_T}{D}\frac{R}{L_{T_i}}
  -\frac{RV_p}{D},
  \label{eq:pf_definition}
\end{equation}
where $R$ is the tokamak major radius.

\begin{figure}
\centering
\includegraphics[width=8.5cm]{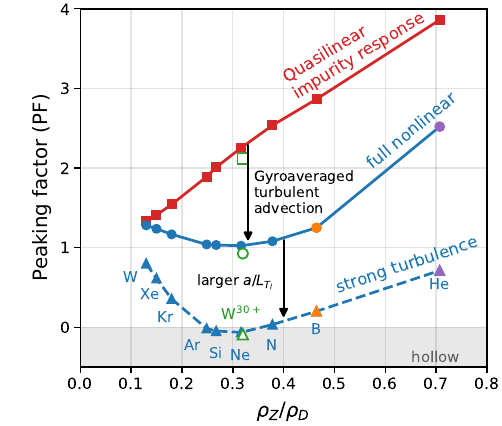}
\caption{Peaking factor (PF), Eq.~\eqref{eq:pf_definition}, versus the impurity thermal gyroradius $\rho_Z$, normalized to the deuterium value $\rho_D$. The baseline response without turbulent E$\times$B advection (red squares) is compared with the full baseline (solid blue circles) and strong-turbulence (dashed blue triangles) responses. Green symbols mark \(\mathrm{W}^{30+}\) in coronal equilibrium at the simulated radius.}
\label{fig:rhoth_pf}
\end{figure}

Figure~\ref{fig:rhoth_pf} shows the zero-flux peaking factor of fully stripped trace impurities from helium to tungsten as a function of their thermal gyroradius. Comparing the nonlinear impurity response in solid blue with the quasilinear response in solid red (description of the QL model in App.~\ref{sec:quasilinear_model}) shows that gyroaveraged turbulent advection lowers the peaking factor throughout the impurity scan and changes its gyroradius dependence, producing a minimum near \(\rho_Z/\rho_D\simeq0.3\).

The solid and dashed blue curves correspond to simulations that retain gyroaveraged turbulent advection but have different turbulent fluctuations because they are driven by different ion temperature gradients, \(a/L_{T_i}=2.56\) and \(4.80\), respectively. The steeper gradient further lowers the PF throughout the scan.

\begin{figure}
\centering
\includegraphics[width=8.5cm]{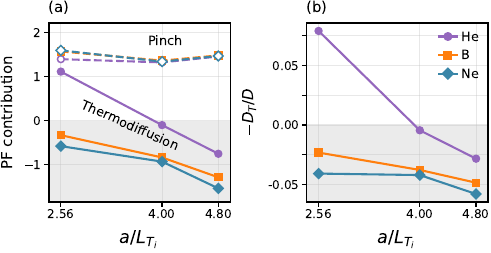}
\caption{(a) Pinch contribution, \(-RV_p/D\) (dashed), and thermodiffusive contribution, \(-(D_T/D)R/L_{T_i}\) (solid), to the peaking factor of He, B, and Ne. Their sum gives the total PF. (b) Normalized thermodiffusive coefficient: \(-D_T/D\).} 
\label{fig:pf_contributions}
\end{figure}

To explain this additional reduction, we separate the thermodiffusive and pinch contributions to the PF in Fig.~\ref{fig:pf_contributions}(a). As \(a/L_{T_i}\) increases, the thermodiffusive contribution, \(-(D_T/D)R/L_{T_i}\), shifts toward stronger screening, reversing sign for helium and becoming more negative for boron and neon, whereas the normalized pinch contribution, \(-RV_p/D\), changes only weakly. This shift reflects the combined increases in \(R/L_{T_i}\) and \(D_T/D\). Panel (b) isolates the latter effect, showing the decrease in \(-D_T/D\) associated with the modification of the deuterium-driven turbulence at larger \(a/L_{T_i}\).

%
%

\paragraph{Reduced tracer model. }

We now focus on tungsten ions, whose thermal gyroradius satisfies $\rho_Z/\rho_D=\sqrt{92}/Z$ when all ions share the same temperature. To isolate the nonlinear FLR effect, we evolve passive trace tungsten in precomputed GX turbulence by solving a reduced gyrokinetic equation along characteristics. Consistent with the large mass and charge of the impurities (see App.~\ref{sec:reduced_dynamics} for numerical verification), the model neglects parallel propagation and retains the magnetic-drift contribution only in the source $-\overline{\mathbf v}_E\cdot\widetilde{\nabla}f_{0Z}$,
\begin{equation}
 \frac{\partial g_Z}{\partial t}
 +\begingroup\color{black} \dot{\mathbf R}\endgroup\cdot\nabla g_Z
 =-\overline{\mathbf v}_E\cdot\widetilde{\nabla}f_{0Z}\begingroup\color{black} ,\endgroup
 \label{eq:reduced_tracer_evolution}
\end{equation}
where $f_{0Z} = n_Z ( m_Z/2\pi T_i)^{3/2} \exp ( - \varepsilon/T_i)$ is the lowest-order impurity distribution, assumed to be a stationary Maxwellian at the main-ion temperature $T_i$, with impurity density $n_Z$ constant on flux surfaces. The perturbation $g_Z(\mathbf R,\varepsilon,\mu,t)$ depends on gyrocenter position $\mathbf R$, kinetic energy $\varepsilon=m_Zv^2/2$, magnetic moment $\mu=m_Zv_\perp^2/(2B)$, and time $t$. Here $v_\perp$ is the velocity component perpendicular to the magnetic field. In Eq.~(\ref{eq:reduced_tracer_evolution}),
\begin{equation}
 \begin{aligned}
 \widetilde{\nabla}f_{0Z}
 &=-f_{0Z}\nabla r\left(
 \frac{1}{L_{n_Z}}+\frac{\varepsilon/T_i-3/2}{L_{T_i}}
 \right)+f_{0Z}\mathbf W_d,\\
 \mathbf W_d
 &=-\frac{\mu\nabla B+ 2(\varepsilon - \mu B) \mathbf b\!\cdot\!\nabla\mathbf b}{T_i},
 \end{aligned}
 \label{eq:reduced_tracer_source}
\end{equation}
represent the mixing of the background density and temperature due to the turbulent E$\times$B drift and the acceleration of the impurities due work done by the magnetic drift. The impurity gyrocenters move only with the gyroaveraged E$\times$B drift,
\begin{equation}
\begingroup\color{black} \dot{\mathbf{R}} = \overline{\mathbf v}_E (\mathbf{R}, t)\endgroup =B^{-1}\mathbf b\times\nabla\overline\phi,
 \label{eq:reduced_tracer_drift}
\end{equation}
where $\mathbf b=\mathbf B/B$, $\mathbf{B}$ is the magnetic field and $\overline{\phi} (\mathbf{R}, t)$ is the turbulent electrostatic potential $\phi$ averaged over a gyro-ring of radius $\rho_\perp=m_Zv_\perp/(ZeB)$ centered at the gyrocenter $\mathbf R$.

For zero initial perturbation, we obtain the nonlinear (NL) response in the prescribed GX field by integrating the source along the trajectories of several impurity markers, 
\begin{equation}
 \begingroup\color{black}
 g_Z \simeq - w_0\sum_p \delta (\mathbf{R} - \mathbf{R}_p^t)\int_0^t\!\mathrm{d}\tau\,
 \overline{\mathbf v}_E(\mathbf R_p^{t-\tau},
 t-\tau)\cdot\widetilde{\nabla}f_{0Z}.
 \endgroup
 \label{eq:reduced_tracer_solution}
\end{equation}
Here, $p$ indexes the markers, $w_0$ is their common
fixed spatial quadrature weight, $\delta(\mathbf{x})$ is the 3D Dirac delta function, and 
\begin{equation}
\mathbf R_p^{\,t}=\mathbf R_p(t) = \mathbf{R}^0_p + \int_0^t\mathrm{d} s\, \overline{\mathbf{v}}_E (\mathbf{R}_p^s, s)
\end{equation}
denotes the position of marker $p$ at time $t$. The advecting drift $\dot{\mathbf R}_p^{\,s}=\overline{\mathbf v}_E^{\,s}=\overline{\mathbf v}_E(\mathbf R_p^{\,s},s)$ enters the trajectory integral and changes where the source is sampled, making $g_Z$ nonlinear in $\bar\phi$. The QL closure sets \(\dot{\mathbf R}=0\) in Eq.~\eqref{eq:reduced_tracer_evolution}, fixing the sampling position at \(\mathbf R_p^{t-\tau}=\mathbf R_p^0\) throughout the integral in Eq.~\eqref{eq:reduced_tracer_solution}, making \(g_Z\) linear in \(\bar\phi\).

Substituting $g_Z$ into Eq.~\eqref{eq:kinetic_flux}, we identify the transport coefficients by separating the density, temperature, and magnetic-drift contributions,
\begin{equation}
 \begin{aligned}
 D&=\frac{1}{n_Z}\biggl\langle\int\!\mathrm d^3v\,f_{0Z}\,
       \mathcal D\biggr\rangle_\theta,\\
 D_T&=\frac{1}{n_Z}\biggl\langle\int\!\mathrm d^3v\,f_{0Z}
       \left(\begingroup\color{black} \frac{\varepsilon}{T_i}\endgroup-\frac32\right)\mathcal D\biggr\rangle_\theta,\\
 V_p&=-\frac{1}{n_Z}\biggl\langle\int\!\mathrm d^3v\,f_{0Z}
       \left(W_d^r\,\mathcal D+W_d^y\,\mathcal D_{ry}\right)\biggr\rangle_\theta,
 \end{aligned}
 \label{eq:reduced_tracer_coefficients}
\end{equation}
where $W_d^r$ and $W_d^y$ are the radial and binormal components of $\mathbf W_d$, and $\langle \ \rangle_\theta$ denotes a poloidal average. The local accumulated radial-velocity correlation is
\begin{equation}
 \mathcal D=
 \biggl\langle
 \overline v_E^{\,r}(\mathbf R_p^{\,t},t)
 \underbrace{
 \int_0^{\tau_{\max}}\!\mathrm d\tau\,
 \overline v_E^{\,r}(\mathbf R_p^{\,t-\tau},t-\tau)
 }_{\text{integrated along the characteristic}}
 \biggr\rangle_{p,t},
 \label{eq:reduced_tracer_correlation}
\end{equation}
with the average taken over markers and sampling times at fixed $\theta$. The accumulated correlation $\mathcal D_{ry}$ replaces the radial component of the E$\times$B drift in the integral along the characteristics of Eq.~(\ref{eq:reduced_tracer_correlation}) with the binormal component. The correlation $\mathcal{D}_{ry}$ contributes only to $V_p$. In our simulations, the correlation integral in Eq.~(\ref{eq:reduced_tracer_correlation}) converges for times greater than $\tau_{\max}=50\,a/c_s$.


\begin{figure}[t]
\centering
\includegraphics[width=\columnwidth]{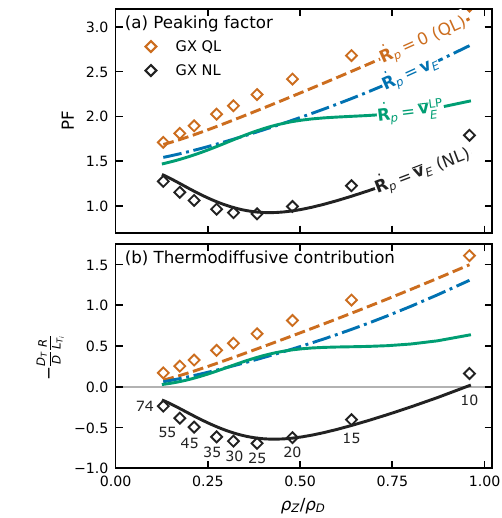}
\caption{(a) Peaking factor and (b) thermodiffusive contribution $-(D_T/D)R/L_{T_i}$. The color code is given by the labels in (a); diamonds show GX simulation, while solid lines correspond to marker studies. Numbers in (b) give the tungsten charge states $Z$ for the black GX diamonds. Green: low-pass filtering is applied such that only $k_\perp\rho_s\leq1.2$ contribute to the advecting gyroaveraged E$\times$B drift.}
\label{fig:tracer_characteristics}
\end{figure}

\paragraph{Tungsten trace response. }
The marker model captures the GX trends for both closures (Fig.~\ref{fig:tracer_characteristics}). For the NL closure (black), panel (b) links the PF minimum to a corresponding minimum in the thermodiffusive contribution. The QL (orange) thermodiffusive contribution instead promotes peaking that increases with gyroradius. This QL trend agrees qualitatively with the thermodiffusion predicted by Eq.~(14) of Ref.~\cite{HelanderZocco2018}.

To isolate FLR effects on nonlinear trajectories, we advect markers with the ungyroaveraged drift \(\dot{\mathbf R}_p=\mathbf v_E\) (blue). The resulting PF approaches the QL estimate. This comparison indicates that the gyroradius dependence of impurity trajectories is the origin of the non-monotonic dependence of the PF on gyroradius observed in the NL closure.

To isolate the effect of short-scale turbulent advection, we low-pass filter the advecting drift \(\dot{\mathbf R}_p\) (green), retaining \(k_\perp\rho_s\leq1.2\). We emphasize that the E$\times$B drift on the right side of Eq.~(\ref{eq:reduced_tracer_evolution}) is not filtered. The low-pass-filtered advecting drift changes the trajectories sampled in \(\mathcal D\) while both gyroaveraged velocity factors retain the full turbulent spectrum. The resulting PF also approaches the QL estimate. This comparison demonstrates the importance of short scales through their influence on impurity trajectories. 
Consistent with this, increasing the GX spectral resolution deepened the PF minimum: converging impurity transport required modes up to \(k_y\rho_s\simeq2.4\) ($\rho_s$ is the deuterium sound gyroradius), beyond those needed for the ITG heat flux, as also found in W7-X simulations~\cite{GarciaRegana2021JPP}. 

\begin{figure}[t]
\centering
\includegraphics[width=\columnwidth]{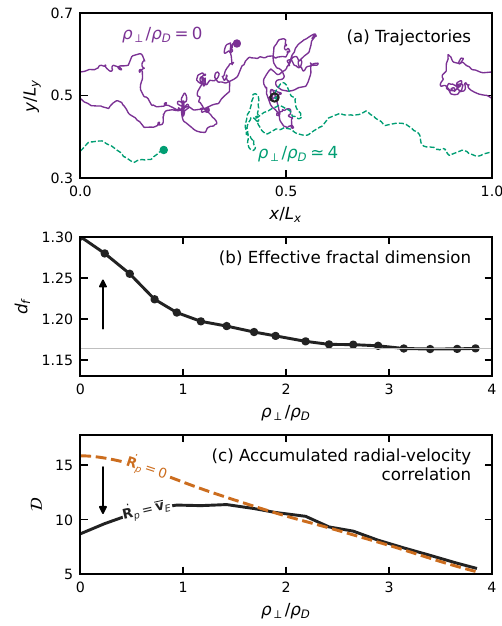}
\caption{Baseline turbulence at $\theta=0$. (a) Trajectories at $\rho_\perp/\rho_D=0$ (purple) and $\simeq4$ (green). (b) Mean effective fractal dimension. (c) Accumulated radial-velocity correlation{\color{black} of QL (orange dashed line) and NL (black full line) simulations}.}
\label{fig:orbit_geometry}
\end{figure}

\paragraph{Trajectories and velocity memory. }
To understand this sensitivity to short scales, Fig.~\ref{fig:orbit_geometry}(a) compares two particles starting at the same position with different gyroradii: zero and $4\rho_D$. The zero-gyroradius trajectory contains numerous small clusters of loops. For the larger radius, gyroaveraging weakens these short-scale structures and the trajectory is smoother.

We characterize this difference using the effective fractal dimension $d_f$ of the trajectories (App.~\ref{sec:fractal}). A larger $d_f$ indicates more pronounced short-scale trajectory structure over the fitted scales. Figure~\ref{fig:orbit_geometry}(b) shows that $d_f$ is larger at small $\rho_\perp$ and decreases as gyroaveraging removes the fine structure. This occurs over the same range of Larmor radii where the accumulated velocity correlation, $\mathcal{D}$, is reduced relative to the QL estimate, Fig.~\ref{fig:orbit_geometry}(c). The correspondence supports the interpretation that repeated changes in drift direction within the clusters of trajectory loops accelerate loss of velocity memory. The dimension provides the geometric diagnostic; $\mathcal D$ measures the resulting transport response. As $\rho_\perp$ increases, these clusters weaken and $\mathcal D$ approaches the QL result. At still larger radii, gyroaveraging attenuates the drift itself and both responses decrease. The NL response therefore rises and then falls, whereas the frozen response decreases throughout the range shown.

\paragraph{Thermodiffusive screening. }
The Maxwellian distribution weights the trajectory responses at different Larmor radii to determine the total impurity flux. Note that $\mathcal D$ depends on $\mu$ but not $\varepsilon$, allowing analytical integration over $\varepsilon$. Defining the local normalized radius $\hat\rho_\perp=\rho_\perp/\rho_Z$ gives
\begin{equation}
\begin{aligned}
  D&=\int_0^\infty\!\mathrm d\hat\rho_\perp\,
      2\hat\rho_\perp \begingroup\color{black} \exp(-\hat\rho_\perp^2)\endgroup\,
      \langle\mathcal D\rangle_\theta(\hat\rho_\perp),\\
  D_T&=\int_0^\infty\!\mathrm d\hat\rho_\perp\,
 \begingroup\color{black}
      2\hat\rho_\perp \exp (-\hat\rho_\perp^2)
      (\hat\rho_\perp^2-1)\langle\mathcal D\rangle_\theta(\hat\rho_\perp).
 \endgroup
\end{aligned}
\label{eq:maxwellian_transport}
\end{equation}
Here, $\hat{\rho}_\perp = \sqrt{m_Zv_\perp^2/2T_i}$ is a gyroradius, normalized by the thermal gyroradius, and $\langle\mathcal D\rangle_\theta$ is evaluated at fixed $\hat\rho_\perp$. For a decreasing temperature profile ($1/L_{T_i} > 0$), impurity particles with lower perpendicular energies cause an inward flux and particles with higher energies an outward flux. Preferential suppression of the low-radius response therefore weakens the inward contribution.

\begin{figure}[t]
\centering
\includegraphics[width=\columnwidth]{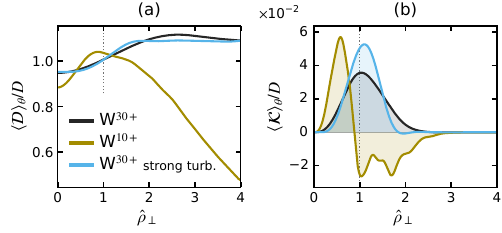}
\caption{(a) Accumulated correlation and (b) thermodiffusion kernel defined in Eq.~\eqref{eq:ibp_transport}, poloidally averaged at fixed $\hat\rho_\perp$. Each curve is normalized by its total diffusivity $D$.}
\label{fig:maxwellian_kernels}
\end{figure}

Integration by parts (IBP) expresses the same thermodiffusion through the slope of the accumulated correlation:
\begin{equation}
 D_T=\int_0^\infty\!\mathrm d\hat\rho_\perp\,
 \underbrace{\hat\rho_\perp^2 \begingroup\color{black} \exp(-\hat\rho_\perp^2)\endgroup
        \frac{\mathrm d\langle\mathcal D\rangle_\theta}
             {\mathrm d\hat\rho_\perp}}_{\langle\mathcal K\rangle_\theta(\hat\rho_\perp)}.
\label{eq:ibp_transport}
\end{equation}
A $\mathcal D$ that increases with $\hat{\rho}_\perp$ contributes positively to $D_T$, favoring screening, while a $\mathcal D$ that decreases with $\hat{\rho}_\perp$ contributes negatively and favors peaking. The weight $\hat{\rho}_\perp^2 \exp( - \hat{\rho}_\perp^2)$ emphasizes the slope of $\mathcal D$ near $\hat\rho_\perp=1$. The signed IBP kernel $\langle\mathcal K\rangle_\theta(\hat\rho_\perp)$ thus relates the impurity thermodiffusive screening or peaking to the slope of the accumulated correlation $\mathcal{D}$. 

Figure~\ref{fig:maxwellian_kernels} illustrates the connection of $\mathcal{D}$ with the kernel $\langle\mathcal K\rangle_\theta$ for $\mathrm W^{30+}$ and $\mathrm W^{10+}$. For $\mathrm W^{30+}$, the accumulated correlation $\mathcal{D}$ in panel (a) increases with $\hat{\rho}_\perp$ across the thermally weighted range near $\hat\rho_\perp=1$, producing a positive IBP contribution. For $\mathrm W^{10+}$, the larger thermal gyroradius makes the Maxwellian sample a broader range of physical gyroradii. The rise in $\mathcal D$ at lower $\hat\rho_\perp$ favors screening, and the fall at higher $\hat\rho_\perp$ opposes it.

These observations explain the formation of a PF minimum. As $\rho_Z\to0$, the accumulated radial-velocity correlation, $\mathcal D$, is nearly constant over the thermally sampled radii, so $D_T$ tends to zero. Increasing \(\rho_Z\) first gives greater weight to the rising part of \(\mathcal D\), strengthening screening. At larger \(\rho_Z\), the weighting also samples the falling part, which opposes screening.

\paragraph{Stronger turbulence. }
The tracer analysis also explains why \(D_T/D\) increases at a larger ion temperature gradient in Fig.~\ref{fig:pf_contributions}(b). Multiplying $\mathcal D$ by a constant leaves this ratio unchanged, so the change comes from the shape of the trajectory response. For $\mathrm W^{30+}$, stronger turbulence steepens the normalized accumulated correlation $\mathcal{D}$ in the thermally weighted range [Fig.~\ref{fig:maxwellian_kernels}(a)], increasing the positive IBP contribution in panel (b).

\paragraph{Conclusion. }
Gyroaveraged turbulent advection reduces impurity peaking in the WEST ITG-dominated regime studied here. The peaking factor decreases for all impurities studied, with a species-dependent nonlinear FLR effect producing a minimum at a particular Larmor radius. A higher ion-temperature gradient strengthens turbulence and further enhances thermodiffusive screening, deepening this minimum. We show that the quasilinear impurity closure misses this physics. This mechanism suggests a route to reducing core impurity accumulation through operating scenarios that enhance turbulent screening and lower impurity peaking.

Gyroradius-dependent impurity trajectories reduce the PF. At small Larmor radii, clusters of short-scale loops are associated with rapid loss of velocity memory. Gyroaveraging weakens these structures before attenuating the drift at larger radii. Together, these effects shape the accumulated radial-velocity correlation, $\mathcal D$.

Short-scale turbulent advection accelerates velocity decorrelation along characteristics, reducing the PF. Capturing this mechanism requires higher spectral resolution for impurity particle fluxes than for the deuterium turbulent heat flux.

Maxwellian averaging connects the Larmor-radius dependence of $\mathcal D$ to thermodiffusion: a correlation that increases with the size of the Larmor radius favors screening, whereas a correlation that decreases with Larmor radius opposes it. The balance between these contributions explains the PF minimum.

\acknowledgments
\paragraph{Acknowledgments. }
The authors would like to thank N. Mandell for discussions about the GX code. 

This research was supported by the SciDAC project ‘Computational Evaluation and Design of Actuators for Core- Edge Integration’ (CEDA) under Contract Number DE-AC02-09CH11466. The United States Government retains a non-exclusive, paid-up, irrevocable, world-wide license to publish or reproduce the published form of this manuscript, or allow others to do so, for United States Government purposes.

This research used resources of the National Energy Research Scientific Computing Center (NERSC), a Department of Energy Office of Science User Facility using NERSC Award ERCAP0028234.

This work has been carried out within the framework of the EUROfusion Consortium, funded by the European Union via the Euratom Research and Training Program (Grant Agreement No 101052200 - EUROfusion). Views and opinions expressed are however those of the author(s) only and do not necessarily reflect those of the European Union or the European Commission. Neither the European Union nor the European Commission can be held responsible for them.

\bibliography{bibliography}

@book{Falconer2003,
  author = {Falconer, Kenneth},
  title = {Fractal Geometry: Mathematical Foundations and Applications},
  edition = {2},
  publisher = {John Wiley \& Sons},
  year = {2003},
  isbn = {0470848618}
}

@article{Theiler1990Lincoln,
  author = {Theiler, James},
  title = {Estimating the Fractal Dimension of Chaotic Time Series},
  journal = {The Lincoln Laboratory Journal},
  volume = {3},
  number = {1},
  pages = {63--86},
  year = {1990},
  url = {https://archive.ll.mit.edu/publications/journal/pdf/vol03_no1/3.1.4.estimatingfractals.pdf}
}

@article{Bierwage2022,
  author = {Bierwage, A. and Shinohara, K. and Kazakov, Y. and Kiptily, V. and Lauber, P. and Nocente, M. and Stancar, Z. and Sumida, S. and Yagi, M. and Garcia, J. and Ide, S. and JET Contributors},
  title = {Energy-selective confinement of fusion-born alpha particles during internal relaxations in a tokamak plasma},
  journal = {Nature Communications},
  volume = {13},
  pages = {3941},
  year = {2022},
  doi = {10.1038/s41467-022-31589-6}
}

@misc{Boozer2021,
  author = {Boozer, A. H.},
  title = {The tritium burn-fraction in {DT} fusion},
  year = {2021},
  eprint = {2106.01304},
  archivePrefix = {arXiv},
  primaryClass = {physics.plasm-ph},
  doi = {10.48550/arXiv.2106.01304}
}

@article{Mandell2024,
  author = {Mandell, N. R. and Dorland, W. and Abel, I. and Gaur, R. and Kim, P. and Martin, M. and Qian, T.},
  title = {{GX}: a GPU-native gyrokinetic turbulence code for tokamak and stellarator design},
  journal = {Journal of Plasma Physics},
  volume = {90},
  pages = {905900402},
  year = {2024}
}

@article{Angioni2025,
  author = {Angioni, C.},
  title = {The impact of tungsten and tungsten transport on H-mode plasmas, experiments and modeling},
  journal = {Nuclear Fusion},
  volume = {65},
  pages = {062001},
  year = {2025}
}

@article{AngioniPeeters2006,
  author = {Angioni, C. and Peeters, A. G.},
  title = {Direction of impurity pinch and auxiliary heating in tokamak plasmas},
  journal = {Physical Review Letters},
  volume = {96},
  pages = {095003},
  year = {2006},
  doi = {10.1103/PhysRevLett.96.095003}
}

@article{Bourdelle2007,
  author = {Bourdelle, C. and Garbet, X. and Imbeaux, F. and Casati, A. and Dubuit, N. and Guirlet, R. and Parisot, T.},
  title = {A new gyrokinetic quasilinear transport model applied to particle transport in tokamak plasmas},
  journal = {Physics of Plasmas},
  volume = {14},
  pages = {112501},
  year = {2007},
  doi = {10.1063/1.2800869}
}

@article{DelgadoAparicio2026,
  author  = {Delgado-Aparicio, Luis F. and Ono, Masayuki and Menard, Jonathan E.},
  title   = {Generalized {Lawson-Cordey-Mills} Accessibility of Fusion Ignition},
  journal = {Phys. Rev. Lett.},
  volume  = {137},
  number  = {11},
  pages   = {115102},
  year    = {2026},
  doi     = {10.1103/mmc9-nzfx}
}

@article{Palade2023,
  author = {Palade, D. I.},
  title = {Peaking and hollowness of low-{Z} impurity profiles: an interplay between {ITG} and {TEM} induced turbulent transport},
  journal = {Nuclear Fusion},
  volume = {63},
  pages = {046007},
  year = {2023},
  doi = {10.1088/1741-4326/acb959}
}

@article{Kappatou2019,
  author = {Kappatou, A. and McDermott, R. M. and Angioni, C. and others},
  title = {Understanding helium transport: experimental and theoretical investigations of low-{Z} impurity transport at {ASDEX Upgrade}},
  journal = {Nuclear Fusion},
  volume = {59},
  pages = {056014},
  year = {2019}
}

@article{McDermott2022,
  author = {McDermott, R. M. and Angioni, C. and Cavedon, M. and Kappatou, A. and Dux, R. and Fischer, R. and Manas, P. and the ASDEX Upgrade Team},
  title = {Validation of low-{Z} impurity transport theory using boron perturbation experiments at {ASDEX Upgrade}},
  journal = {Nuclear Fusion},
  volume = {62},
  pages = {026006},
  year = {2022},
  doi = {10.1088/1741-4326/ac3cd9}
}

@article{Manas2020,
  author = {Manas, P. and Kappatou, A. and Angioni, C. and McDermott, R. M. and {the ASDEX Upgrade Team}},
  title = {Light impurity transport in tokamaks: on the impact of neutral beam fast ions},
  journal = {Nuclear Fusion},
  volume = {60},
  number = {5},
  pages = {056005},
  year = {2020},
  doi = {10.1088/1741-4326/ab77e8}
}

@article{Ostuni2022,
  author = {Ostuni, V. and Morales, J. and Artaud, J.-F. and Bourdelle, C. and Manas, P. and Fedorczak, N. and Dumont, R. and Goniche, M. and Maget, P. and Peysson, Y. and the WEST Team},
  title = {Core radiative collapse characterisation and integrated modelling in {WEST} plasmas},
  journal = {Nuclear Fusion},
  volume = {62},
  number = {10},
  pages = {106034},
  year = {2022},
  doi = {10.1088/1741-4326/ac8cd6}
}

@article{Patel2024,
  doi = {10.21105/joss.05866},
  url = {https://doi.org/10.21105/joss.05866},
  year = {2024},
  publisher = {The Open Journal},
  volume = {9},
  number = {95},
  pages = {5866},
  author = {Patel, Bhavin S. and Hill, Peter and Pattinson, Liam and
            Giacomin, Maurizio and Bokshi, Arkaprava and Kennedy, Daniel and
            Dudding, Harry G. and Parisi, Jason F. and Neiser, Tom F. and
            Jayalekshmi, Ajay C. and Dickinson, David and Ruiz Ruiz, Juan},
  title = {Pyrokinetics - A Python library to standardise gyrokinetic analysis},
  journal = {Journal of Open Source Software}
}

@inproceedings{Goniche2020,
  author = {Goniche, M. and Ostuni, V. and Bourdelle, C. and others},
  title = {Tungsten behavior in WEST lower-hybrid-current-drive plasmas},
  booktitle = {AIP Conference Proceedings},
  volume = {2254},
  pages = {030002},
  year = {2020}
}

@misc{Dominski2026b,
  author = {Dominski, J. and Churchill, R. M. and Sanchez-Villar, A. and Parra, F. I.},
  title = {{DATAMAK}},
  howpublished = {DOE CODE},
  year = {2026},
  note = {Software Record 62}
}

@article{Maget2020,
  author = {Maget, P. and Manas, P. and Frank, J. and Nicolas, T. and Agullo, O. and Garbet, X.},
  title = {An analytic model for the collisional transport and poloidal asymmetry distribution of impurities in tokamak plasmas},
  journal = {Plasma Physics and Controlled Fusion},
  volume = {62},
  pages = {105001},
  year = {2020}
}

@article{Puetterich2010,
  author = {Puetterich, T. and Neu, R. and Dux, R. and Whiteford, A. D. and O'Mullane, M. G. and Summers, H. P.},
  title = {Calculation and experimental test of the cooling factor of tungsten},
  journal = {Nuclear Fusion},
  volume = {50},
  pages = {025012},
  year = {2010}
}

@article{Maget_PPCF2022,
	doi = {10.1088/1361-6587/ac63e0},
	url = {https://doi.org/10.1088/1361-6587/ac63e0},
	year = 2022,
	month = {may},
	publisher = {{IOP} Publishing},
	volume = {64},
	number = {6},
	pages = {069501},
	author = {Patrick Maget and Pierre Manas and Judith Frank and Timoth{\'{e}}e Nicolas and Olivier Agullo and Xavier Garbet},
	title = {Corrigendum: An analytic model for the collisional transport and poloidal asymmetry distribution of impurities in tokamak plasmas (2020 Plasma Phys. Control. Fusion 62 105001)},
	journal = {Plasma Physics and Controlled Fusion}
}

@article{Fajardo_PPCF2022,
	doi = {10.1088/1361-6587/ac5b4d},
	url = {https://doi.org/10.1088/1361-6587/ac5b4d},
	year = 2022,
	month = {apr},
	publisher = {{IOP} Publishing},
	volume = {64},
	number = {5},
	pages = {055017},
	author = {D Fajardo and C Angioni and P Maget and P Manas},
	title = {Analytical model for collisional impurity transport in tokamaks at arbitrary collisionality},
	journal = {Plasma Physics and Controlled Fusion}
}

@article{TemaBiwole2026,
  author = {Tema Biwole, A. and Candy, J. and Belli, E. A. and Sfiligoi, I. and Howard, N. T. and Odstrcil, T. and Rodriguez-Fernandez, P.},
  title = {Asymptotic mass and charge scaling for trace impurity transport in tokamaks},
  journal = {Physics of Plasmas},
  volume = {33},
  number = {9},
  pages = {093904},
  year = {2026},
  doi = {10.1063/5.0342635}
}

@article{Barnes2012,
  author = {Barnes, M. and Parra, F. I. and Dorland, W.},
  title = {Turbulent Transport and Heating of Trace Heavy Ions in Hot Magnetized Plasmas},
  journal = {Physical Review Letters},
  volume = {109},
  pages = {185003},
  year = {2012},
  doi = {10.1103/PhysRevLett.109.185003}
}

@article{HelanderZocco2018,
  author = {Helander, P. and Zocco, A.},
  title = {Quasilinear particle transport from gyrokinetic instabilities in general magnetic geometry},
  journal = {Plasma Physics and Controlled Fusion},
  volume = {60},
  pages = {084006},
  year = {2018},
  doi = {10.1088/1361-6587/aac8b7}
}

@article{Mollen2013,
  author = {Moll{\'e}n, A. and Pusztai, I. and F{\"u}l{\"o}p, T. and Moradi, S.},
  title = {Impurity transport in trapped electron mode driven turbulence},
  journal = {Physics of Plasmas},
  volume = {20},
  pages = {032310},
  year = {2013},
  doi = {10.1063/1.4796196}
}

@article{GarciaRegana2021JPP,
  author = {Garc{\'i}a-Rega{\~n}a, J. M. and Barnes, M. and Calvo, I. and Parra, F. I. and Alcus{\'o}n, J. and Davies, R. and Gonz{\'a}lez-Jerez, A. and Moll{\'e}n, A. and S{\'a}nchez, E. and Velasco, J. L. and Zocco, A.},
  title = {Turbulent impurity transport simulations in {Wendelstein 7-X} plasmas},
  journal = {Journal of Plasma Physics},
  volume = {87},
  pages = {855870103},
  year = {2021},
  doi = {10.1017/S0022377820001543}
}

@article{FulopNordman2009,
  author = {F{\"u}l{\"o}p, T. and Nordman, H.},
  title = {Turbulent and neoclassical impurity transport in tokamak plasmas},
  journal = {Physics of Plasmas},
  volume = {16},
  pages = {032306},
  year = {2009},
  doi = {10.1063/1.3083299}
}

\appendix
\setcounter{secnumdepth}{1}

\section{Plasma parameters}
\label{sec:testcase}
The baseline parameters of this plasma are \(T_i/T_e\simeq0.618\), \(a/L_{n_D}\simeq a/L_{n_e}\simeq1.17\), \(a/L_{T_i}\simeq2.56\), \(a/L_{T_e}\simeq3.99\), \(\nu_D\simeq0.004\,c_s/a\), and \(\nu_e\simeq0.118\,c_s/a\). The small thermal to magnetic pressure ratio $\beta\simeq0.16\%$. Self-collisions of trace impurities ($n_Z/n_e=10^{-5}$) are negligible. The geometry parameters computed with Pyrokinetics~\cite{Patel2024} are: \(r/a\simeq0.48\), \(R_0/a\simeq5.53\), \(q\simeq1.88\), \(\hat{s}\simeq0.777\), shift \(\simeq -0.073\), \(\kappa\simeq1.14\), \(d\kappa/dr\simeq0.039\), \(\delta\simeq -0.014\), and \(d\delta/dr\simeq0.23\). The numerical parameters for the baseline GX simulation are $y_0=20$ (binormal box length in units of $2\pi\rho_s$), $n_x=320$ (radial grid points), and $n_y=144$ (binormal grid points).

\section{Computational tools}
\label{sec:computational_tools}

\paragraph{GX-Replay. }
\label{sec:gx_replay}

GX-Replay (GX-R) evolves trace impurities in turbulent fields previously computed with GX~\cite{Mandell2024}. The main-plasma turbulence is computed once, and we reuse its saved history while varying impurity species, gradients, or the equations of motion for the trace particles. Prescribing the fields does not impose a quasilinear impurity response: gyroaveraged turbulent advection is included unless explicitly removed. Replaying the same turbulence enables controlled comparisons between impurity models without changes in the turbulence realization, and reduces the cost of parameter scans.

\paragraph{Tracer-particle code. }
\label{sec:tracer_code}

For each sampled pair $(\theta_j,\mu_k)$, we load 1,024 markers at independent uniform random radial and binormal positions in the periodic perpendicular domain. This full-$f$ tracer representation uses equal, fixed marker weights. We advance each marker with the advecting drift $\dot{\mathbf R}_p$ at fixed $\theta_j$ and $\mu_k$. The source integral along each trajectory gives the marker's contribution to $g_Z$ [Eq.~\eqref{eq:reduced_tracer_solution}]. Poloidal planes are selected from the uniform GX $\theta$ grid. The baseline $\mu$ grid is nonuniform, with denser sampling near zero. The spatial-Jacobian-weighted poloidal average is $\langle A\rangle_\theta=\sum_j J_j A_j/\sum_j J_j$, where $J_j$ is the spatial Jacobian at $\theta_j$. The $\mu$ grid is used to integrate the response over magnetic moment when evaluating transport coefficients. After gyrophase integration, the velocity-space measure is $\mathrm{d}^3v=(2\pi B/m_Z)\,\mathrm{d}\mu\,\mathrm{d}v_\parallel$. At fixed $\mu$, changing from $v_\parallel$ to $\varepsilon$ adds a Jacobian factor $1/(m_Z|v_\parallel|)$ for each sign of $v_\parallel$.

\paragraph{Agentic assistance. }
\label{sec:agentic_assistant}

OpenAI Codex 5.5, 5.6, 6.1 supported the development and debugging of GX-Replay and its postprocessing scripts. Datamak~\cite{Dominski2026b} and its Lite skill (see below) supported Codex-based agent workflows for simulation orchestration and provenance tracking. Codex-based agents were used to check derivation, grammar, text flow, as well as launch existing scripts. All analysis procedures were defined by the authors, who independently verified the generated code, numerical results, and figures.

\paragraph{Datamak. }
\label{sec:datamak}

\begin{figure}[tb]
\centering
\includegraphics[width=\columnwidth]{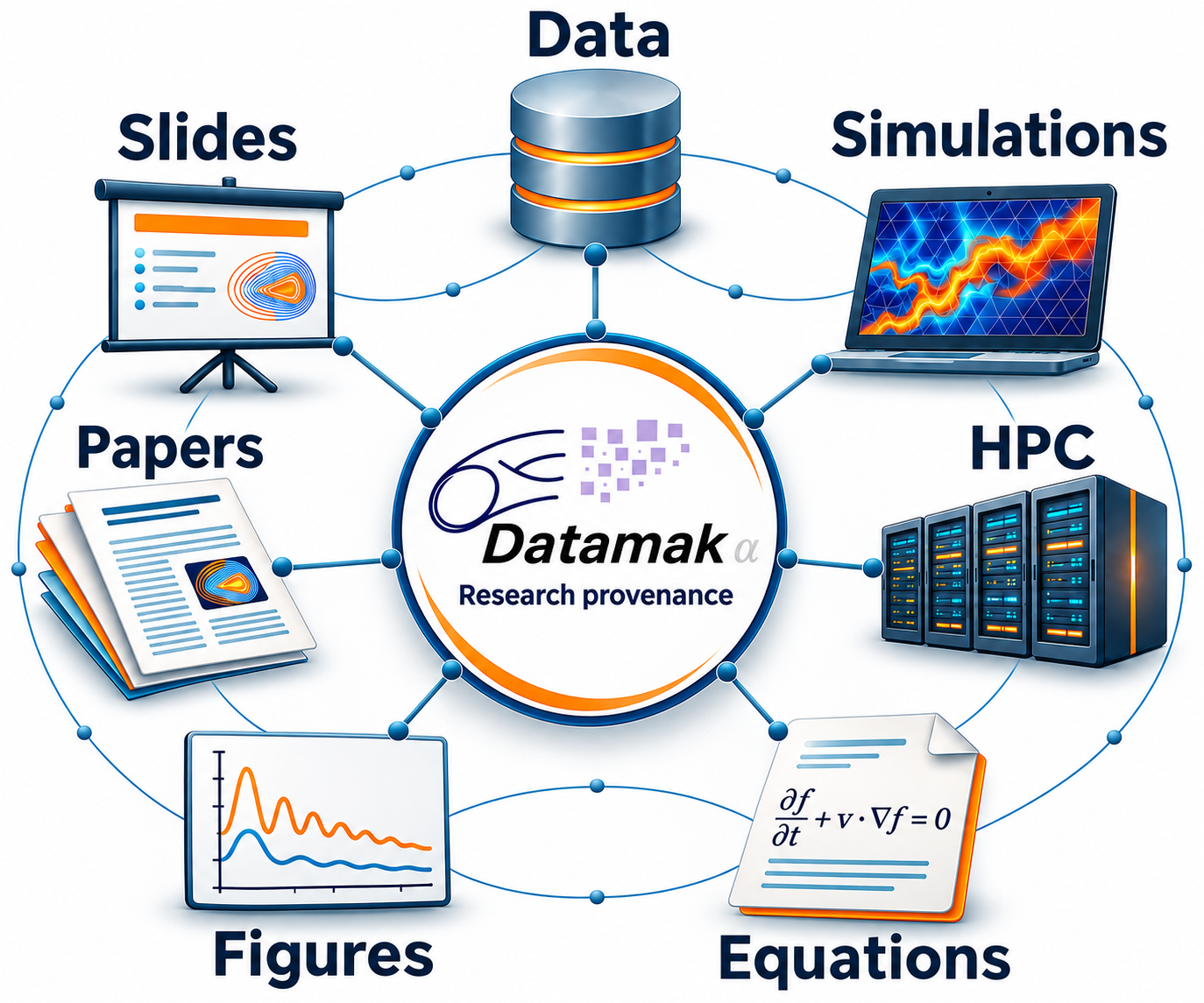}
\caption{Datamak Lite records the connections between computational work and research products as the physicist interacts with an agent. Conceptual illustration generated with OpenAI ImageGen.}
\label{fig:datamak_workflow}
\end{figure}

After a one-time installation of the open-source Datamak Lite tool~\cite{Dominski2026b}, the agentic assistant records and organizes the computational work automatically as the physicist interacts with it. Figures and results are linked to their simulations, source code, input data, and analysis scripts, including storage and archive locations (Fig.~\ref{fig:datamak_workflow}). This reduces the uncertainty related to delegating tasks to an agent. Interacting with the agent makes the work traceable and reproducible, helps reduce errors, and keeps the physicist in control of the published results.

\section{Quasilinear impurity model}
\label{sec:quasilinear_model}

For impurities, the quasilinear model couples a linear impurity response to the main-plasma turbulence. Kappatou et al.~\cite{Kappatou2019} modeled this turbulence with linear modes weighted by a spectrum informed by earlier nonlinear simulations~\cite{Mollen2013}. Here, the turbulence comes directly from a nonlinear electron--deuterium GX simulation. The impurity response remains linear in both cases.

This linear impurity response omits turbulent advection, $\overline{\mathbf v}_E\cdot\nabla g_Z$. In the reduced tungsten model, this omission freezes the characteristics, $\dot{\mathbf R}_p=0$. Replaying the same nonlinear field history for QL and NL impurity responses isolates the effect of turbulent impurity advection.

\section{Reduced-dynamics tests}
\label{sec:reduced_dynamics}

\begin{figure*}[t]
\centering
\includegraphics[width=\textwidth]{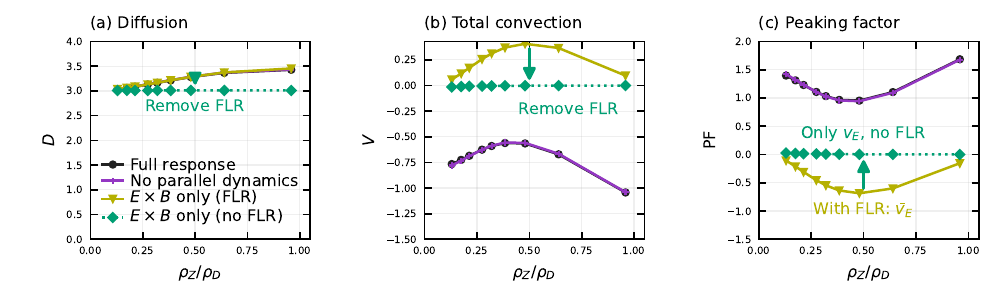}
\caption{Reduced-dynamics GX-R tests for tungsten: (a) diffusion; (b) total convection; (c) PF. Arrows indicate removal of all FLR effects. Black curves are always underneath the purple ones in this figure.}
\label{fig:reduced_dynamics}
\end{figure*}

Figure~\ref{fig:reduced_dynamics} compares four electrostatic GX-R responses to the same prescribed nonlinear turbulence in a separate tungsten scan with lower resolution: $y_0=28.2$, $n_x=250$, and $n_y=100$. Table~\ref{tab:reduced_dynamics} lists the tested equations, with $h_Z=g_Z+(Ze f_{0Z}/T_i)\overline\phi$ and the negligible collision term omitted.

\begin{table}[htb]
\caption{Gyrokinetic equations for the four GX-Replay models compared in Fig.~\ref{fig:reduced_dynamics}.}
\label{tab:reduced_dynamics}
\setlength{\tabcolsep}{0.005\columnwidth}
\setlength{\arrayrulewidth}{0.3pt}
\noindent
\begin{ruledtabular}
\begin{tabular}{ll}
Model & Evolution equation \\
\hline
\noalign{\vskip4pt}
\parbox[c]{0.22\columnwidth}{\raggedright Full response} &
\begin{minipage}{0.76\columnwidth}
\(\displaystyle
\begin{aligned}
 &\partial_t g_Z+v_\parallel\nabla_\parallel h_Z
 -\frac{\mu}{m_Z}\nabla_\parallel B\,\partial_{v_\parallel}h_Z\\
 &+(\mathbf v_d+\overline{\mathbf v}_E)\cdot\nabla h_Z
 =-\overline{\mathbf v}_E\cdot\nabla f_{0Z}.
\end{aligned}
\)
\end{minipage} \\[4pt]
\hline
\noalign{\vskip4pt}

\parbox[c]{0.20\columnwidth}{\raggedright No parallel dynamics} &
\begin{minipage}{0.76\columnwidth}
\(\displaystyle
 \partial_t g_Z+(\mathbf v_d+\overline{\mathbf v}_E)\cdot\nabla h_Z
 =-\overline{\mathbf v}_E\cdot\nabla f_{0Z}.
\)
\end{minipage} \\[4pt]
\hline
\noalign{\vskip4pt}

\parbox[c]{0.20\columnwidth}{\raggedright $E\times B$ only (FLR)} &
\begin{minipage}{0.76\columnwidth}
\(\displaystyle
 \partial_t g_Z+\overline{\mathbf v}_E\cdot\nabla g_Z
 =-\overline{\mathbf v}_E\cdot\nabla f_{0Z}.
\)
\end{minipage} \\[4pt]
\hline
\noalign{\vskip4pt}

\parbox[c]{0.20\columnwidth}{\raggedright $E\times B$ only (no FLR)} &
\begin{minipage}{0.76\columnwidth}
\(\displaystyle
 \partial_t g_Z+\mathbf v_E\cdot\nabla g_Z
 =-\mathbf v_E\cdot\nabla f_{0Z}.
\)
\end{minipage} \\[4pt]
\end{tabular}
\end{ruledtabular}
\par\smallskip\noindent In the no-FLR case, gyroaveraging is also removed from the particle-flux diagnostic.
\end{table}

Removing parallel dynamics barely changes the curves. Removing magnetic drifts shifts the convection and PF, while a PF minimum persists. Removing all FLR effects makes the PF nearly zero and independent of Larmor radius. Note that the $E\times B$ only (FLR) case omits the magnetic-drift source in addition to not including the magnetic drift in the motion of the markers, whereas Eq.~\eqref{eq:reduced_tracer_evolution} retains it through $\mathbf W_d$. These tests support the reduced tracer model which is compared directly with GX in Fig.~\ref{fig:tracer_characteristics}.

\section{Finite-scale fractal dimension of tracer trajectories}
\label{sec:fractal}

We use box counting, a technique from fractal geometry~\cite[Secs.~3.1 and~3.2]{Falconer2003}, to probe short-scale structures in particle trajectories. The resulting effective dimension characterizes the complexity of the trajectory over a finite range of resolved scales. This does not imply that the trajectories are fractal.

For each marker $p$, we count the number $N_p(\epsilon)$ of square boxes of side $\epsilon$ that its trajectory crosses. Smaller boxes resolve finer structures. The effective dimension $d_f$ is obtained by fitting the logarithmic count averaged over all particles,
\begin{equation}
 \frac1M\sum_{p=1}^{M}\ln N_p(\epsilon)
 =c-d_f\ln\epsilon,
 \label{eq:box_counting_fit}
\end{equation}
where $M$ is the number of markers. We use the same fit interval, $\epsilon\simeq\rho_s$--$16\rho_s$ in tracer length units at every Larmor radius. 

A larger \(d_f\) means that the geometric-mean box count grows more rapidly as the box size decreases. Here, $d_f$ quantifies the geometric importance of small trajectory loops over the chosen scales. Its value depends on the fit interval, finite sampling, and grid alignment; a noninteger slope alone does not establish fractality~\cite{Theiler1990Lincoln}.

\end{document}